\documentclass{article}
\usepackage[final]{neurips_2021}

\setcitestyle{super,comma,compress,open={},close={}}

\providecommand{\bibcommenthead}{}

\usepackage{graphicx}
\usepackage{caption}
\usepackage{algorithm}
\usepackage{listings}
\usepackage{algorithmic}
\usepackage{amsmath}
\usepackage{booktabs}
\usepackage{multirow}
\usepackage[outdir=./]{epstopdf}
\usepackage{enumitem}
\usepackage{subcaption}
\usepackage{subfloat}
\usepackage{newfloat}
\usepackage{svg}
\usepackage[normalem]{ulem}
\usepackage{framed}
\usepackage{mdframed}
\usepackage{xcolor}
\usepackage{lipsum}
\usepackage{float}
\usepackage{hyperref}
\usepackage{tabularx}
\usepackage{verbatim}
\usepackage{tikz}
\usepackage{tcolorbox}
\usetikzlibrary{shapes, positioning}
\usepackage{diagbox}
\usepackage{tikz}
\usetikzlibrary{arrows.meta, positioning}
\usepackage[normalem]{ulem}
\usepackage{array,diagbox,booktabs,xcolor,makecell}

\definecolor{shadecolor}{gray}{0.9}
\newcommand{\Revision}[1]{\textcolor{black}{#1}}

\usepackage{array}
\newcolumntype{L}[1]{>{\raggedright\let\newline\\\arraybackslash\hspace{0pt}}m{#1}}
\newcolumntype{C}[1]{>{\centering\let\newline  \\\arraybackslash\hspace{0pt}}m{#1}}
\newcolumntype{R}[1]{>{\raggedleft\let\newline \\\arraybackslash\hspace{0pt}}m{#1}}

\AtBeginDocument{%
  \providecommand\BibTeX{{%
    \normalfont B\kern-0.5em{\scshape i\kern-0.25em b}\kern-0.8em\TeX}}
}
\begin{document}
\title{\Revision{Large Language Models for Computational Social Science}}

\author{%
\textbf{Fengli Xu}$^{1}$ \quad \textbf{Chenyang Shao}$^{1}$ \quad \textbf{Lin Chen}$^{2}$ \quad \textbf{Qingbin Zeng}$^{1}$ \quad \textbf{Zhilong Chen}$^{1}$ \\ \quad \textbf{Nicholas Sukiennik}$^{1}$ \quad \textbf{Jingyi Wang}$^{1}$ 
\textbf{Chen Gao}$^{1}$ \quad \textbf{Huandong Wang}$^{1}$ \quad \textbf{Jianxun Lian}$^{3}$ \\ \quad 
\textbf{Qingguo Meng}$^{1}$ \quad 
\textbf{Xing Xie}$^{3}$ \quad \textbf{Yong Li}$^{1}$ \quad \textbf{James Evans}$^{4,5}$ \\
${1}$ Department of Electronic Engineering, Beijing National Research Center for \\ Information Science and Technology, Tsinghua University, China;\\
${2}$ Department of Computer Science and Engineering, The Hong Kong University of Science \\and Technology, Hong Kong, China; \\
${3}$ Microsoft Research Asia, China; \\
${4}$ Knowledge Lab \& Department of Sociology, University of Chicago, USA;\\
${5}$ Santa Fe Institute, USA;\\
\texttt{liyong07@tsinghua.edu.cn, jevans@uchicago.edu}}

\maketitle
\begin{abstract}
Large language models (LLMs) are transforming computational social science. This review examines how LLMs now serve four distinct research roles: subjects that simulate human behaviour, assistants that automate analysis, collaborators that generate hypotheses, and evaluators that audit and improve research quality. We analyze recent advances across sociology, political science, psychology, anthropology, economics, and related fields, revealing how LLMs accelerate discovery while creating new methodological paradigms. This transformation arrives as society itself becomes saturated with AI agents—making LLMs both our research tools and \Revision{authentic} research subjects. Yet fundamental challenges persist. LLMs struggle with causal inference, raise urgent ethical concerns about privacy and misinformation, and their ability to reproduce social complexity remains \Revision{uneven and} unproven. We identify critical research directions for harnessing LLMs' potential while addressing their limitations. As AI reshapes human society, understanding this transformation requires the very tools driving it—a recursive challenge that \Revision{will} define the future of social science.
\end{abstract}

\maketitle

\section{Introduction} 

\Revision{Computational social scientists can now track society in real time. Instead of relying primarily on self-report surveys or interviews, researchers can use digital traces from apps, social media, and administrative records to explore pressing questions, such as how (mis)information spreads, how people form political opinions, how communities respond to crises, and how individuals make economic decisions~\cite{lazer2009computational,lazer2020computational,vosoughi2018spread,bail2018exposure,kryvasheyeu2016rapid,einav2014economics}. This has led to new ways of studying individual behavior and collective social dynamics at a scale and temporal resolution that traditional methods alone cannot provide.
Recently, rapid advances in AI are further extending the research of computational social science, offering new ways to analyze social data, design research protocols, simulate behavior, and evaluate outcomes~\cite{ziems2024can}.} 

\Revision{Paradoxically, this expanding measurement capacity arrives at precisely the moment when AI models encoding social and cultural data are being embedded into agentic systems that act within the very domains we seek to measure, shifting the distributions of behavior under observation~\cite{gabriel2025,chen2026aiagent,brinkmann_machine_2023}. This reflexive entanglement compounds more familiar concerns about bias, hallucination, the homogenization of synthetic populations, and the risk that LLMs flatten the very heterogeneity social science exists to capture~\cite{cheng2023compost,xie_using_2025,zhou2024unibias, wang_large_2025}. The same forces that complicate our methods are also reshaping the social world we study. As AI agents enter commerce, governance, communication, and intimate life, the targets of social inquiry are no longer solely human, and the character of authentic, evolving sociality is being remade even as we observe it~\cite{gabriel2025}. In this narrative review, we explore how LLMs provide new solutions for classic and emerging social science challenges, alongside honest appraisal of the problems they pose and the novel research opportunities they open. }

\begin{tcolorbox}[
  title=Box 1. Evolution of Large Language Model Methodologies and Their Relevance to Computational Social Science,
  colback=gray!5, colframe=gray!60, arc=2mm, boxrule=0.5pt, left=4mm, right=4mm, top=2mm, bottom=2mm
]
\phantomsection
\label{box:llm_evolution}
\begin{tikzpicture}
  \draw[gray!60, line width=1pt, shorten >=2pt, shorten <=2pt, -{Latex[length=3mm, width=2mm]}] (0,10.0) -- (0,-0.9);

  \filldraw[gray!60] (0,9.7) circle (2.5pt);
  \node[anchor=base west, align=left, text width=\dimexpr\linewidth-1cm\relax] at (0.5,9.7)
  {\textbf{Transformer Architecture (2017)} \\ 
  \textit{Representative Model:} \textsc{Transformer}~\cite{Vaswani2017AttentionIA}\\ 
  The self-attention mechanism enabled long-range contextual understanding and parallel computation. \textit{This architectural breakthrough became the foundation for all subsequent model families, supporting scalable modeling of social discourse and communication patterns.}};

  \filldraw[gray!60] (0,7.2) circle (2.5pt);
  \node[anchor=base west, align=left, text width=\dimexpr\linewidth-1cm\relax] at (0.5,7.2)
  {\textbf{Large Embedding Models (2018)} \\ 
  \textit{Representative Model:} \textsc{BERT}~\cite{Devlin2019BERTPO} \\ 
  Transformer-based contextual embeddings captured bidirectional semantics and nuanced meaning. \textit{This enabled automated text classification, stance detection, and opinion mining across large-scale social datasets.}};

  \filldraw[gray!60] (0,5.1) circle (2.5pt);
  \node[anchor=base west, align=left, text width=\dimexpr\linewidth-1cm\relax] at (0.5,5.1)
  {\textbf{Large Language Models (2020)} \\ 
  \textit{Representative Model:} \textsc{GPT-3}~\cite{Brown2020LanguageMA} \\ 
  Scaling up transformer architectures introduced few-shot learning and general-purpose adaptability. \textit{This opened the possibility of automated survey design and dynamic hypothesis generation without retraining.}};

  \filldraw[gray!60] (0,2.95) circle (2.5pt);
  \node[anchor=base west, align=left, text width=\dimexpr\linewidth-1cm\relax] at (0.5,2.95)
  {\textbf{Reinforcement Learning from Human Feedback (2022)} \\ 
  \textit{Representative Model:} \textsc{ChatGPT}~\cite{openai_chatgpt_2022} \\ 
  Aligning model outputs with human feedback embeds communicative norms and value preferences, \textit{allowing models to emulate real-world dialogue, perspective-taking, and cultural alignment within behavioral research.}};

  \filldraw[gray!60] (0,0.8) circle (2.5pt);
  \node[anchor=base west, align=left, text width=\dimexpr\linewidth-1cm\relax] at (0.5,0.8)
  {\textbf{Reasoning Models (2024)} \\ 
  \textit{Representative Model:} \textsc{OpenAI o1~\cite{openai_o1_2024} / DeepSeek-R1~\cite{DeepSeekAI2025DeepSeekR1IR}} \\ 
  Integrating process reward modeling and stepwise reasoning enables multi-step inference and transparent logic chains. \textit{Their structured problem decomposition and long-range coherence make them ideal for simulating participant reasoning and collaborative dynamics in social experiments.}};

\end{tikzpicture}
\end{tcolorbox}

The immense growth of open textual data on the Web has driven the development of AI techniques for natural language processing~\cite{chowdhary2020natural}. A series of innovative AI training approaches, including pre-training~\cite{zoph2020rethinking}, fine-tuning~\cite{howard2018universal}, reinforcement learning from human feedback (RLHF)~\cite{bai2022training}, and direct preference optimization~\cite{rafailov2024direct} have together given rise to the novel research paradigm of pre-training \emph{large language models} (LLMs) on massive general corpora and adapting them to specific task through prompts, fine-tuning, and mechanistic steering~\cite{chen2025persona,kim2025linear}.
These LLMs exhibit a wide array of emergent capabilities beyond natural language~\cite{wei2022emergent}, including few-shot learning, human-like reasoning, role-playing, and more. A recent benchmark study finds that off-the-shelf LLMs can achieve competitive performance across various computational social science tasks in a ``zero-shot'' or simply prompted setting, covering the traditional social science domains of sociology, political science, psychology, anthropology, economics, and many related subfields ~\cite{ziems2024can}. 
In this way, LLMs, pre-trained on Web-scale corpora, offer a powerful resource for computational social scientists to harness the latent capabilities of measurement and simulation in large behavioral datasets\Revision{~\cite{nabavi2026using, chen2026aiagent}}. 
We summarize the broader evolution and implications of these models for computational social science in Box~\ref{box:llm_evolution}.

Of course, these advances are driven by forces beyond the scope of social inquiry. Technology companies are actively developing protocols for AI agents that can serve as online moderators, informational assistants, creative thought partners, fiduciary agents, and even social and romantic partners. This underscores the significance and urgency of using LLMs in computational social science, as the social world itself is poised to be suffused with AI agents across domains of commerce, governance, and society~\cite {gabriel2025}. Despite the importance of these developments, we note that this review focuses on LLMs \textit{for} social science, and not social science \textit{for} the study of LLMs in society. We believe that AI in society constitutes a distinct topic that warrants its own review, with major contributions already evident in psychology, sociology, political science, philosophy, and other domains.

Against the backdrop of rapidly improving LLMs~\cite{gpt5, gemini25pro, claude37sonnet}, much recent work explores the opportunities they open for computational social science. Most of these studies aim to advance the scientific understanding of human behavior through simulating or analyzing human behavioral data. For example, Argyle et al. found that prompting can turn LLMs into effective proxies for human sub-populations and emulate response distributions for political science research~\cite{argyle2023out}. 
In a similar vein, researchers have tested LLMs' ability to simulate human participants and reproduce classic experiments in psychology~\cite{demszky2023using}, behavioral economics~\cite{horton2023large}, sociology~\cite{kim2023ai, kozlowski2024silico}, and cognitive science~\cite{dillion2023can}. 
Moreover, recent studies claim that LLMs can be leveraged to automate data analysis, such as detecting political positions~\cite{wu2023large} and generating human-like responses~\cite{mellon2024ais}. 
In addition to simulation and data analytics, social scientists have explored using LLMs to propose novel hypotheses, identify important references, and draft research reports. 
These works demonstrate the potential for LLMs to augment and accelerate computational social science investigation, but raise concerns about the relevance and quality of that research. 
The multidisciplinary nature of this emerging area underscores the pressing need for a comprehensive survey to organize existing research within an expansive framework that catalyzes future work.  

To this end, we \Revision{offer a narrative review of research} that incorporates LLMs at various stages of computational social science.  
Because this trend is inseparable from advances in LLMs, we \Revision{consider} their essential components in Section 2 and explain why and how they can benefit social research. 
We organize \Revision{our} literature review according to the role LLMs play in research. Specifically, we provide a taxonomy that summarizes the usage of LLMs in recent study as \emph{research subjects} to simulate behavioral and social interaction data, \emph{research assistants} to carry out concrete research plan, \emph{research collaborators} to engage in generative conceptual work, and \emph{research evaluators} to provide useful feedback.
Then, in Section 4, we review literature from the five classical social science disciplines, including \emph{sociology}, \emph{political science}, \emph{psychology}, \emph{economics}, and \emph{anthropology}, noting important work in adjacent fields (e.g., communications, management) and subfields (e.g., urban studies, science of science), which have witnessed important LLM applications. 
Finally, we summarize open challenges and define future directions for this emerging research area.

\section{LLM Roles in Social Science Research}

In this section, we review recent social science studies that incorporate LLM techniques. We organize literature by the roles LLMs play in the research process (see Table 1). Across recent studies, computational social scientists have shown the potential for LLMs to serve as research subjects, assistants, collaborators, and evaluators, which is illustrated in Figure 1.

\subsection{Research Subjects}

LLMs can serve as hyper-realistic research subjects capable of role-playing social, cultural, or psychological identities~\cite{shanahan2023role,vezhnevets2023generative}. By incorporating contextual information, such as personality, group norms, and historical background, into prompts, LLMs can simulate social actors that behave consistently across conditions~\cite{chen2023large, zhou2023characterglm}. 
Traditional social science sometimes faces barriers in obtaining high-quality behavioral or attitudinal data; simulated responses from LLMs offer a scalable and reproducible complement~\cite{kozlowski2025simulating, anthis2025llm}. 
Applications range from survey simulation to behavioral sequence modeling and multi-agent interaction.

\subsubsection{Generating Survey Responses}
LLM-based survey simulation treats the model as a respondent capable of adopting demographic or ideological profiles. Studies have used this approach for public opinion estimation~\cite{sanders2023demonstrations,kim2023ai}, psychological assessment~\cite{dillion2023can,huang2026designing}, and user evaluation~\cite{hamalainen2023evaluating}. 
Conditioning prompts on social, cultural, or historical background information markedly improves demographic alignment and interpretability~\cite{argyle2023out,park2024generative}.  
These studies highlight that prompt specification operates as a methodological control: how researchers frame context and perspective directly influences the stability, bias, and realism of simulated survey data.

Nevertheless, limitations qualify these advantages. LLMs can reproduce or amplify biases~\cite{demszky2023using,abid2021persistent,zhou2024unibias}, compress opinion variance~\cite{cheng2023compost,neumann2024diverse}, and display hyper-accuracy distortion~\cite{hagendorff2023human}. Studies reveal inconsistencies: American Community Survey responses fail to capture human heterogeneity~\cite{dominguez2023questioning}, economic games show collapsed distributions~\cite{xie_using_2025}, and simulated citizens manifest lower diversity~\cite{zhang2025llms}. These limitations suggest simulated surveys should complement rather than replace human data, serving primarily to pretest instruments or explore response patterns. Future work should focus on benchmarking synthetic–human alignment~\cite{kozlowski2025simulating}, standardizing prompt design~\cite{argyle2023out}, and improving bias correction~\cite{zhou2024unibias, cobra2026}.

\subsubsection{Simulating Behavior Sequences} 

Behavioral analysis is critical in computational social science, but collecting sequences of human behavior is often difficult due to privacy concerns and complexity. 
LLMs can simulate various roles and generate human-like behavior~\cite{chen2026aiagent, kolluri-etal-2025-finetuning}, revealing potential to serve as substitutes for human research subjects~\cite{wang2025user}. 
Park et al.~\cite{park2023generative} develop a sophisticated agentic system integrating perception, memory and reasoning, enabling agents to ``live" intelligently in a virtual town, with follow-up work showing simulation quality improves when proxying agent memory with interview data~\cite{park2024generative}. 

Recent studies emphasize external grounding~\cite{sumers2023cognitive, kozlowski2025simulating}, linking simulated agents to spatial layouts, infrastructure, and social networks~\cite{yan2024opencity}. Behavioral plausibility increases when reasoning is constrained by environmental cues. Validation should be understood as iterative calibration rather than binary accuracy testing. When simulated outcomes diverge from observed data, researchers can refine alignment through targeted fine-tuning, enhanced contextual grounding, or hybrid human–AI evaluation.

\subsubsection{Simulating Social Interaction}~\label{subsec:agent-based simulation}
A growing body of research explores LLMs in multi-agent settings to study social interaction and collective behavior. 
While traditional agent-based modeling relies on rule-based agents~\cite{macy2002factors, de2014agent}, LLM-based agents generate actions through natural language reasoning, allowing more flexible and context-dependent interactions~\cite{cao2025subjective,piao2025agentsociety,ren2024emergence,ashery2025emergent}.

\textbf{Pairwise interactions} model dyadic exchanges between two agents in repeated decision-making, studying cooperation, negotiation, and trust.  
LLMs reproduce familiar patterns in prisoner's dilemma and public goods games~\cite{warnakulasuriya2025evolution,xie2024can,horton2023large}, while human–LLM studies reveal that declared agent identity strongly influences cooperation and trust~\cite{jiang2025trust,xie2024can}. These simulations capture foundational mechanisms of reciprocity, framing, and adaptation.

\textbf{Groupwise interactions}: Zhang et al.~\cite{zhang2023exploring} design role-based agent teams that debate and refine strategies, while Wang et al.~\cite{wang2023unleashing} and Cao et al.~\cite{cao2025subjective} explore creative problem-solving with structured role assignments that improve outcomes. Role differentiation supports stable collaborations and a clear division of labor, consistent with findings from organizational research.

\textbf{System-level dynamics}: Gao et al.~\cite{gao2023s} simulate social media where agents with emotional profiles decide whether to post under varying exposure conditions, capturing sentiment and misinformation spread.  
Piao et al.~\cite{piao2025agentsociety} develop the AgentSociety platform that supports up to 10,000 agents in realistic environments for experiments on polarization and collective response. 
New infrastructures like OASIS~\cite{yang2024oasis} extend capacities to millions of agents.

LLM-based social interaction simulations should explore emergent mechanisms rather than predict specific real-world outcomes. Major challenges remain in long-horizon stability, mitigating bias, and ensuring ecological validity. Addressing these requires advances in reasoning scaffolds~\cite{chen2025persona,xie_using_2025}, diversified training corpora~\cite{agiza2024politune,chu2023language}, and hybrid validation combining simulated and empirical data~\cite{park2024generative, larooij2026validation}.

In sum, LLMs serve as methodological tools for hypothesis testing rather than as substitutes for human participants. They can support pre-testing, counterfactual exploration, and mechanism probing, but may compress human heterogeneity, reproduce biases, and miss contextual or institutional constraints.
Future work should therefore emphasize transparent reporting of prompts and sampling procedures, and validation against observed behavioral data.

\subsection{Research Assistants} 

LLMs can serve as research assistants for computational social science investigations. Representative tasks include managing human subjects, supporting experimental protocols, analyzing textual content, and mining social networks.

\subsubsection{Interviewing Human Subjects} 
LLMs' conversational abilities enable them to conduct structured interviews with human subjects, opening possibilities for scalable qualitative research. AI interviewers can follow protocols, ask follow-up questions, and maintain conversational flow~\cite{park2024generative, sun2025comparing}. Researchers have used LLM interviews to build ``banks'' of perspectives for benchmarking LLM performance at human simulation~\cite{park2024generative}. 
Systems like LadderChat~\cite{hanschmann2024ladderchat}, LM-Interview~\cite{li2024lm} and LLMREI~\cite{korn2025llmrei} specialize in domain-specific tasks, automating question generation, flow control, and post-interview analysis. Studies report consistent delivery~\cite{tuggener2024role}, reduced interviewer bias~\cite{manodnya2024exploring}, and effective scaling~\cite{wuttke2024ai}, with response quality comparable to human interviews~\cite{sun2025comparing, korn2025llmrei}. Limitations include challenges interpreting ambiguous or emotional responses~\cite{li2024lm}, inability to read non-verbal cues~\cite{kaiyrbekov2025automated}, and privacy concerns~\cite{jin2024cladder}, which we extensively discuss in the Discussion below.

\subsubsection{Supporting Experiments}
LLMs can assist in human experiments by generating experimental stimuli and mediating interactions, enabling controlled studies that scale.

\textbf{Generating experimental stimuli}: LLMs have been used to create tailored content for experimental interventions, including prompts, messages, and counterfactual scenarios. Velez and Liu~\cite{velez2025confronting} leveraged LLMs to create customized arguments varying systematically in content and framing, while Hackenburg and Margetts~\cite{hackenburg2024evaluating} generated experimental message variants to investigate behavioral responses.

\textbf{Mediating experimental interactions}: Researchers have deployed LLMs as interactive agents guiding human participation. Argyle et al.~\cite{argyle2023leveraging} demonstrated LLMs can suggest real-time rephrasings to improve dialogue quality, while Shahid et al.~\cite{shahid2024examining} showed participants co-writing comments with LLMs contribute more constructive, less toxic discourse.

\subsubsection{Analyzing Textual Content} \label{sec:textualcontent}
Researchers have used LLMs as powerful assistants for textual analysis, including annotation, coding, summarization, topic analysis, and interpretation.
 
\textbf{Annotation:}
Zero-shot LLMs can produce accurate text annotations for relevance, topic, framing, and stance detection~\cite{gilardi2023chatgpt,tornberg2023chatgpt}, often aligning more closely with experts than crowd workers. Chain-, tree-, and graph-of-thoughts reasoning improves performance~\cite{wei2022chain,yao2024tree,besta2024graph}, though fine-tuned models may still outperform zero-shot approaches~\cite{qin2023chatgpt,ziems2024can}.

\textbf{Coding:}
Coding discovers and labels qualitative data with meaningful indices~\cite{glaser2017discovery}. For deductive coding~\cite{gale2013using}, LLMs can scalably organize textual data with theoretically-defined codes~\cite{chew2023llm}. For inductive coding, LLMs can identify and distill themes~\cite{zhang2023qualigpt} given concrete task descriptions. Although LLM-generated codes may not align precisely with human ones~\cite{parfenova-etal-2025-text}, their self-consistency may be treated as culturally ``alien'' research assistants contributing complementary insight~\cite{zhang2023qualigpt,evans2024algorithmic}.

\textbf{Summarization:} 
LLMs can efficiently summarize large textual volumes, capturing themes for review or analysis~\cite{fan2025invisible}. 
Xiao et al.~\cite{xiao2023enhancing} demonstrate effective extraction of structured event patterns from news text, while Goyal et al~\cite{goyal2022news} show humans prefer LLM-generated summaries over those produced by human analysts.

\textbf{Topic analysis:} 
LLMs enable the identification, extraction, and analysis of topics based on their knowledge and textual assessments. Pham et al.'s TopicGPT~\cite{pham2023topicgpt} uncovers latent topics with better human alignment and interpretability, while fine-tuning can improve topic accuracy and efficiency at scale~\cite{kajoluoto2024internet}.

\textbf{Explanation:}
LLMs have been used to assist in providing social scientific interpretations and explanations. Jiang et al.~\cite{jiang2023balanced} show LLMs can augment classifications with explanations. Vats et al.~\cite{vats2023llms} demonstrate good performance in legal Statute Prediction, with moderately accurate explanations even when Judgment Prediction is weaker. Recent reasoning models deepen explanation quality through implicit trial and correction~\cite{xu2025towards,kim2026reasoning}.

LLMs demonstrate natural capabilities in textual analysis, but caution is needed to flag disagreements~\cite{chew2023llm} and monitor unfaithfulness~\cite{turpin2023language}. Proper integration requires rigorous human-in-the-loop validation, testing robustness with multiple models or prompts, and maintaining transparency rather than treating LLM outputs as failed or infallible.

\subsubsection{Mining Social Networks} \label{subsec:social_network}

LLMs have been used for social network analysis by summarizing ego networks for bot detection~\cite{feng2024does} and influence campaign identification~\cite{luceri2023leveraging}, augmenting network structures through synthetic node generation~\cite{yu2023empower}, and enhancing structural analysis by identifying meaningful patterns in heterogeneous networks~\cite{chen2024large}. Nevertheless, whole-graph understanding remains limited by token constraints as current network representations scale poorly~\cite{wang2024can,guo2023gpt4graph}.

In sum, as research assistants, LLMs can automate and scale a wide range of analytical text-based tasks, although their outputs require careful validation. 
They are most useful for tasks with explicit criteria and inspectable intermediate outputs, such as annotation, coding, and summarization, where researchers can verify results against task-specific standards.
Over-reliance on these outputs without human oversight can miss nuance and amplify bias. Therefore, it is recommended to use LLMs for structured, verifiable tasks, while retaining human experts for interpretation. Future work should build models with more robust causal reasoning and develop novel architectures to handle data complexity and mitigate nuanced biases.

\subsection{Research Collaborators}

Unlike research assistants who play supportive roles, LLMs show promise engaging conceptually as research collaborators. 
LLMs' advanced reasoning capabilities~\cite{kaplan2020scaling, webb2023emergent, wei2022chain, yao2024tree, sun2023survey}, especially in recent reasoning models~\cite{xu2025towards}, enable them to tackle conceptual tasks requiring abstract and logical thinking. 
We summarize work in three areas: literature review, hypothesis proposing, and protocol design.

\subsubsection{Reviewing Literature}

Engaging with prior work involves retrieving, interpreting, organizing, and identifying conceptual lacunae. Recent work shows that LLMs can support navigating large and fragmented literatures. Joos et al.~\cite{joos2024cutting} show LLMs substantially reduce systematic review workload, while Gehrmann et al.~\cite{gehrmann2024large} find LLMs perform comparably in relevance judgments but require human oversight for contextual accuracy. Agarwal et al.~\cite{agarwal2024litllms} present LitLLMs, which benchmark LLMs across retrieval, clustering, and summarization tasks, noting that models capture thematic relations effectively but struggle with synthesis.

Hsu et al.~\cite{hsu2024chime} introduce CHIME for hierarchically organizing scientific studies, helping identify patterns across works. Dennstädt et al.~\cite{dennstadt2024title} and Oami et al.~\cite{oami2024performance} find LLMs accurately classify abstracts and screen citations in biomedical reviews, accelerating evidence identification. Scherbakov et al.~\cite{scherbakov2025emergence} suggest models can detect emerging research trends across large corpora. Overall, LLMs are evolving from retrieval aids to collaborators in literature exploration, providing scalability and structural insight while human researchers contribute interpretation and critical evaluation.

Beyond retrieval, LLMs identify missing core citations~\cite{hao2024hlmcite} and detect irrelevant references. Hallucination remains a concern, with GPT-4 generating fictional references in 5.4\% of cases~\cite{lehr2024chatgpt}, emphasizing the continuing need for human verification.

\subsubsection{Proposing Hypotheses}

Developing scientific hypotheses involves moving from established observations to speculative possibilities~\cite{almaatouq2024beyond}. In social science, LLMs can mine large corpora to identify emerging phenomena and generate testable hypotheses. Yang et al.~\cite{yang2023large} demonstrate how LLMs can generate plausible hypotheses from unstructured web data, aligning empirical and theoretical patterns. For example, in discussions of remote work, an LLM might propose hypotheses linking workplace flexibility to urban migration patterns, drawing on the literature on residential choice and labor markets. Si et al.~\cite{si2024can} find model-generated concepts display higher novelty but lower feasibility, suggesting LLMs excel at creative recombination but require human judgment to assess implementability. Recent work extends this to comparative research~\cite{wang2023learning}, proposing cross-national hypotheses by identifying parallels across contexts. Hypothesis generation is becoming a joint effort: LLMs rapidly connect ideas across domains while researchers provide theoretical grounding and causal intuitions and designs.

\subsubsection{Designing Research Protocols}

Designing research protocols requires anticipating uncertainty, specifying procedures, and testing methodological robustness. In social research, LLMs have assisted in constructing survey instruments by generating question variants, identifying ambiguous wording, and suggesting counterbalancing schemes. Manning et al.~\cite{manning2024automated} combine LLMs with structural causal models to design controlled behavioral experiments, automatically generating experimental conditions that isolate causal mechanisms. LLMs support qualitative protocol design by proposing interview guides, suggesting theoretical sampling strategies, and identifying potential confounds~\cite{baek2024researchagent}. These systems act like active reviewers, generating alternative designs, flagging missing control variables, and revealing logical inconsistencies. Through iterative feedback, LLMs help researchers examine design choices more carefully and articulate reasoning behind methodological decisions, supporting reflective research planning and strengthening inferences.

In sum, LLMs as research collaborators extend beyond task execution to conceptual contribution, combining broad knowledge integration with structured reasoning. Rather than substituting for human insight, they complement it by broadening perspectives, refining logic, and promoting reflective inquiry. 
Their main value lies in expanding the space of possible questions, hypotheses, and designs, but this generative capacity also requires caution: model outputs may be plausible but infeasible, novel but weakly grounded, or supported by incomplete or hallucinated references.
Researchers should treat LLMs as brainstorming partners whose outputs require rigorous vetting and integrate them with domain expertise and causal frameworks for effective collaboration.

\subsection{Research Evaluators}

As research increasingly becomes human-AI hybrid activity~\cite{watkins2024guidance}, 
LLMs play valuable roles as constructive evaluators, demonstrating proficiency in research protocol validation and review generation.

\subsubsection{Evaluating Research Protocols}

The LLM-as-a-judge paradigm~\cite{zheng2023judging} validates annotations and outputs to ensure reliability and reproducibility. Frameworks range from LLM-Eval's simple prompt-based validation~\cite{lin2023llmeval} to comprehensive domain-specific pipelines~\cite{raju2024constructing, li-etal-2025-generation}. 
Street~\cite{street2024llm} provides a theoretical framework for understanding these validation mechanisms, while Shankar et al.~\cite{shankar2024who} enable interactive alignment of LLM evaluations with user preferences.
Recent systems such as TrustJudge further address inconsistency in LLM-based evaluation, including score-comparison and pairwise-transitivity failures~\cite{wang2026trustjudge}.
Human-in-the-loop mechanisms enhance validation: Pan et al.~\cite{pan2024humancentered} show selective human verification of uncertain LLM annotations improves efficiency and accuracy, while Wang et al.~\cite{wang2024humanllma} show LLM-generated explanatory rationales help humans identify erroneous labels more effectively. 
By identifying inconsistencies and surfacing hidden dependencies, LLMs enhance the transparency and reproducibility of research designs.

\subsubsection{Critiquing Research Outcomes}

LLMs' language-processing capabilities make them competent reviewers of research quality prior to formal submission. 
Liang et al.~\cite{liang_can_2024} find GPT-4 has limited ability to replicate human reviews when assessed against real \textit{Nature} and \textit{ICLR} reviews, with LLM reviews deemed helpful but less satisfactory for weaker papers. 
Methods to enhance review ability range from simple prompting~\cite{li_sentiment_2024} to multi-agent debates~\cite{d2024marg}. 
Ke et al. propose CritiqueLLM~\cite{ke_critiquellm_2024}, leveraging references and fine-tuning, while Peng et al.~\cite{peng_review-llm_2024} fine-tune for personalized reviews. Weber~\cite{weber_other_2024} discusses institutional implications of automated reviewing. Recent work combines human and automated assessments to mitigate bias~\cite{tyser_ai-driven_2024,du_llms_2024}, reflecting a shift toward hybrid frameworks. Despite persistent issues with accuracy and transparency~\cite{yu_is_2024, zhou_is_2024}, LLMs are becoming valuable complements, offering structured feedback and surfacing weaknesses, thereby contributing to more reflective and iterative review processes.

In summary, LLMs as research evaluators can review protocols, identify inconsistencies, and provide early critiques of research outputs. Through more transparent and iterative evaluation, they complement human expertise. Nevertheless, their feedback may be generic, superficial, overconfident, or sensitive to prompt framing~\cite{du-2025-titletrap}; therefore, their critiques should be treated as formative input, with human experts retaining final judgment. Future work should focus on fine-tuning, agentic design, and methods for anticipating unintended consequences of LLM critiques.

\section{Domains}
In this section, we examine how LLMs support the \textit{Big Five}~\cite{cioffi2014introduction} domains in social science: sociology, political science, psychology, anthropology, and economics. While professional social science disciplines (e.g., management, communication) and subfields (e.g., urban science, science of science) increasingly interact with LLMs, we focus on the Big Five social sciences for coherent synthesis, discussing related fields that fall under these core disciplines.
In each domain we survey, LLMs have shown the potential to provide scalable, automated solutions that align with ongoing research inquiries and assist researchers in solving key research problems (see Table 2). The following subsections examine how LLMs support these fields and illustrate their role in advancing research, drawing on examples from recent literature.

\subsection{Sociology}
Sociology, the study of human social life, seeks to understand the structure, life cycle, and consequences of human social forms ranging from relationships and groups to organizations and institutions, with special attention to the shared meanings and behaviors they produce and perpetuate~\cite{giddens2006sociology}. 
The field faces a longstanding methodological tension between the interpretive depth required to capture micro-meanings and the empirical scale needed to reveal macro-social and cultural regularities. 
LLMs help bridge this divide by providing both a generative and analytical substrate for modeling social life. 

As \textbf{research subjects}, LLMs can serve as controllable proxies for human actors, allowing sociologists and sociologically oriented organizations and communications scholars to examine the mechanisms of social response and interaction under reproducible conditions. 
They have been adopted to emulate survey respondents whose answers reflect prior experiences~\cite{kim2023ai} or affiliations~\cite{kozlowski2024silico}, reproducing appropriate individual responses to the General Social Survey~\cite{park2024generative}.
In cultural contexts, LLMs reveal implicit cultural norms through cross-linguistic probing~\cite{yin2022geomlama}, and reproduce human-like transmission biases through iterative retelling tasks~\cite{acerbi2023large}.
Nevertheless, recent work reveals that LLM-simulated populations often exhibit reduced demographic and attitudinal diversity compared to human samples~\cite{argyle2023out,cheng2023compost}, and LLMs demonstrate sycophancy bias by adapting responses to align with perceived user expectations rather than maintaining consistent personas~\cite{sharma2023towards}. These limitations suggest that simulated subjects may systematically underrepresent the full range of human social variation. Despite individual simulation limitations, extending from individuals to collectives, LLMs can replicate classic sociological phenomena such as the ``Wisdom of Crowds''~\cite{aher2023using,kim2026reasoning} and simulate group interactions where opinion convergence~\cite{gao2023s}, coordination~\cite{suzuki2024evolutionary}, and conflict~\cite{hua2023war} emerge through mechanisms including trust formation, leadership differentiation, and emotional alignment~\cite{xu2023exploring}.
As \textbf{research assistants}, LLMs expand analytic capacity by extracting meaning, structure, and norms from vast corpora and social networks~\cite{fan2025invisible,golder2014digital}. They assist in detecting social bots~\cite{feng2024does}, anomalous users~\cite{chang2024sega}, and meaningful network structures~\cite{chen2024large}, and can extract and compare norms across cultures to support dialogue systems preventing norm violation~\cite{fung2022normsage,hua2024sadas}.
As \textbf{research collaborators}, LLMs participate in the creative process of theory formation.
Drawing on open-domain corpora as observational input, they can propose hypotheses about social behavior and cultural change that extend beyond existing frameworks~\cite{yang2023large}.
When coupled with structural causal models, LLMs further enable automated experimental design for large-scale simulations of negotiations and auctions, integrating inductive discovery with causal inference~\cite{manning2024automated}.
As \textbf{research evaluators}, LLMs have been used to identify overlooked citations~\cite{hao2024hlmcite} and function as reflexive partners prompting researchers to reconsider assumptions and articulate alternative interpretations~\cite{hayes2025conversing}.

\subsection{Political Science}
Political science, the study of power, governance, and collective decision-making, faces enduring challenges in capturing both the empirical complexity of political attitudes and the interpretive richness of political discourse~\cite{goodin2009oxford}. Traditional methods often struggle to scale across diverse populations and contexts, making it difficult to systematically analyze how opinions, institutions, and information dynamics interact. LLMs bring new opportunities to address these challenges by providing a flexible, generative substrate for modeling public opinion, simulating political processes, and automating complex analytic tasks at scale.

As \textbf{research subjects}, LLMs have enabled political scientists to generate synthetic public opinion samples that closely match human survey data in US and Western contexts~\cite{argyle2023out}, model the dynamics of collective opinion~\cite{piao2025emergence}, simulate deliberation and polarization~\cite{potter2024hidden,burton_how_2024}, and test interventions such as news feed redesign or cross-partisan dialogue in silico~\cite{tornberg2023simulating}. 
These advances expand the methodological toolkit of political science, allowing for scalable hypothesis testing and experimentation~\cite{Zheng2026Simulating,argyle2025testing}.
In the role of \textbf{research assistants}, LLMs automate labor-intensive tasks such as coding stances~\cite{tornberg2023chatgpt}, labeling partisan content~\cite{wu2023large}, and extracting policy positions~\cite{lan2024stance}, often outperforming human annotators in classifying political alignment~\cite{lee_semantic_2025}. 
In experimental research, LLMs generate and test persuasive messages showing effectiveness comparable to human-written content in shifting policy attitudes~\cite{argyle2025testing,bai_llm-generated_2025,tessler2024ai}.
As \textbf{research evaluators}, LLMs are beginning to provide meta-reviews of research output, surfacing methodological weaknesses, and critiquing the consistency of research designs and annotation protocols~\cite{kozlowski2025simulating}.
Nevertheless, the role of LLMs as research collaborators in political science remains underdeveloped; current research mainly applies LLMs to simulating political processes and automating analytical tasks rather than engaging them as conceptual partners in hypothesis generation or research protocol design.
While LLMs have advanced political science capabilities, persistent challenges remain in epistemic validity, bias, and representation of marginalized populations~\cite{qu_performance_2024,peng2026beyond}. This suggests the importance of balancing innovation with critical scrutiny and pluralism in LLM use~\cite{kozlowski2024silico}.

\subsection{Psychology}

Psychology, the study of human minds and behavior, seeks to understand how thoughts, emotions, and motivations arise from cognitive processes, neurological substrates, and social interactions, shaping individual experience and adaptive functioning, and how they may be productively altered through therapeutic intervention~\cite{james1892psychology}. 
One of the discipline's central challenges lies in linking the subjective and the measurable, capturing inner experience robustly across individuals and contexts while safeguarding the privacy and sensitivity of personal data.
LLMs enter this space as both models of cognition and partners in analysis, enabling researchers to probe, simulate, and intervene in simulated mental processes at an unprecedented scale~\cite{demszky2023using, ke2024exploring,wang2024survey,goldstein2025temporal}.

As \textbf{research subjects}, LLMs simulate diverse personality profiles~\cite{jiang2023personallm,huang2026designing} and model counselor-client interactions~\cite{wang2024towards,qiu2024interactive}, offering a controlled environment to evaluate therapeutic strategies without exposing individuals to untested interventions.
Nevertheless, LLMs exhibit systematic biases in psychological assessment, including a pervasive WEIRD psychology bias (Western, Educated, Industrialized, Rich, Democratic) where AI-human correlations are strong for WEIRD populations but substantially weaken for non-WEIRD samples~\cite{hashimoto2024perils}. Additionally, LLMs consistently score higher on positive personality traits and lower on negative traits compared to human distributions, reflecting training biases that limit their validity as research subjects~\cite{zhan2025toward}.
As \textbf{research assistants}, LLMs amplify psychological assessment through large-scale annotation of sentiment, stance, and hate speech~\cite{zhu2023can}, and enable adaptive interventions providing emotional support for vulnerable communities~\cite{lissak2024colorful}, personalizing health coaching~\cite{meywirth2024designing}, and combating loneliness~\cite{satake2025conversational,sha2024relational}.
However, the deployment of LLMs in therapeutic contexts raises significant ethical concerns, including the risk of inappropriate or harmful advice, the absence of genuine empathy and relational depth, potential liability issues when interventions fail, and the danger that vulnerable individuals may develop dependence on AI systems that cannot provide genuine human connection or crisis intervention~\cite{sharma2023human,chen2025leveraging, badawi2026can}.
As \textbf{research collaborators}, LLMs participate in the generative process of theory-building. 
By extracting causal pairs of concepts from the literature and performing link prediction on the constructed concept network, LLMs propose psychological hypotheses that connect activities and outcomes, such as online social connectivity and well-being~\cite{tong2024automating}.
They can also automate the development of personality scales, achieving reliability, validity, and fit comparable to those of conventional methods~\cite{hernandez2023ai}.
As \textbf{research evaluators}, LLMs contribute to methodological rigor and training.
They can evaluate the quality of randomized control trials (RCTs) at scale against the Consolidated Standards of Reporting Trials (CONSORT) guidelines~\cite{srinivasan2025evaluating} with human-level accuracy.  
In clinical education, LLMs have the potential to automate aspects of supervision and training~\cite{stade2024large}, by offering real-time feedback and corrective suggestions to less-experienced practitioners such as peer counselors or trainees~\cite{sharma2023human}.

\subsection{Anthropology}
Anthropology is the study of human emergence and human cultures, languages, behaviors, and societies, past and present, seeking to identify and explain patterns arising from the full range of human phenomena~\cite{tylor1871primitive}. The field faces a persistent challenge: how to rigorously compare, interpret, and synthesize cultural processes across immense diversity, while remaining attentive to local nuance and power dynamics. LLMs introduce new opportunities for anthropology by enabling scalable modeling of cultural patterns, automating labor-intensive ethnographic analysis, and supporting cross-cultural conceptual innovation. 

As \textbf{research subjects}, LLMs are systematically interrogated for the ways they encode and generate cultural values, social identities, and behavioral repertoires. 
New benchmarks allow anthropologists to evaluate cross-cultural value awareness~\cite{zhao_worldvaluesbench_2024, alkhamissi2026hire,myung_blend_2024} and regional knowledge balance~\cite{hauser_large_2024}, while multi-agent simulations enable modeling of emergent norms and value pluralism~\cite{al_project_2024,tao_cultural_2024}.
As \textbf{research assistants}, LLMs are increasingly leveraged to automate data analysis~\cite{varnum_large_2024}, support participatory research in linguistically complex or resource-limited settings~\cite{zhao_enhancing_2025}, and accelerate the extraction or structuring of ethnographic information~\cite{kozlowski2025simulating}. They also enable scalable annotation and coding in multi-dialectal environments~\cite{dinh_multi-dialect_2024}.
As \textbf{research collaborators}, LLMs are beginning to participate in conceptual and methodological innovation, generating novel hypotheses about cultural change~\cite{binz_how_2025}, and proposing new frameworks for understanding transmission and variation~\cite{laurito_aiai_2025}.
Meanwhile, the use of LLMs as research evaluators for meta-reviewing anthropological research protocols and outputs remains absent from the literature.
While LLMs expand anthropology's methodological toolkit, they also reproduce cultural bias, risk flattening marginalized perspectives, and exhibit AI-AI bias in preferring AI-generated outputs~\cite{abdurahman_primer_2025,wang_large_2025}. 
A primary challenge for anthropology involves engaging LLMs as both tools and objects of critical inquiry, ensuring that their deployment enriches rather than undermines the discipline's commitment to diversity and reflexivity~\cite{binz_how_2025, lamoureaux2026language}.

\subsection{Economics}
Economics, the study of how people produce, exchange, and distribute resources to meet human wants and needs, seeks to explain the forces shaping value, competition, and collective welfare~\cite{marshall1890principles}.
A core challenge of economics involves explaining how individual decisions, shaped by cognitive limitations and strategic interdependence, aggregate into market dynamics and macroeconomic order.
LLMs offer new opportunities to address this challenge, with their simulation capability to model boundedly rational and heterogeneous agents, their interactions~\cite{horton2023large}, and their analytical capability to extract behavioral, institutional, and policy mechanisms from large-scale textual and numerical data.

As \textbf{research subjects}, LLMs function as boundedly rational decision-making systems that exhibit learning and perform strategic communication in economic contexts.
On the individual level, prompt-engineered LLMs can simulate realistic work and consumption decisions~\cite{li2023large}, economic survey responses~\cite{zhang2025socioverse}, trading in a stock market~\cite{lopez2025can}, and game-theoretic behavior~\cite{xie2024can, Hashimoto2026LLM}.
However, simulation studies reveal concerning limitations: LLM agents often exhibit reduced behavioral diversity compared to human economic actors, clustering around stereotypical behaviors and failing to capture the full distribution of risk preferences, time discounting, and strategic reasoning~\cite{xie_using_2025}. 
Moreover, LLMs can fail at basic economic reasoning tasks, as evidenced by Anthropic's recent demonstration~\cite{anthropic2025projectvend} that even advanced models make irrational purchasing decisions in simulated vending-machine scenarios, underscoring continuing gaps in economic rationality.
Collectively, macroeconomic regularities including price elasticity, Okun's Law, and the Phillips Curve emerge from LLM agent interactions~\cite{li2023large,feng2025simcity}, and LLM collectives demonstrate potential for converging toward improved fiscal policies through decentralized voting~\cite{karten2025llm}.
As \textbf{research assistants}, LLMs integrate behavioral insights with large-scale data processing, learning macroeconomic narratives from social media~\cite{gueta2024can}, producing explainable financial forecasts~\cite{yu2023temporal}, and assisting in code generation for reproducing studies~\cite{song2025code,korinek2023generative}.
As \textbf{research collaborators}, LLMs contribute to hypothesis generation in empirical economics through designed workflows that enforce leakage testing and validation~\cite{ludwig2025large}.
As \textbf{research evaluators}, LLMs can evaluate the coherence of research plans by generating counterarguments and potential weaknesses~\cite{korinek2023language}.
LLMs also appear able to distinguish the quality of economic analyses effectively, although biases toward prominent institutions and individuals highlight the need for careful oversight~\cite{pataranutaporn2025can}.

Across the core social science fields and their relatives, LLMs are addressing key research problems ranging from political sentiment analysis and scientific discovery to psychological experiments, urban analytics, and interaction dynamics, providing deep and scalable insights into field-specific complexities. In each case, questions of bias, homogeneity, and fidelity remain, with new approaches to counteract these limitations continuously~\cite{xie_using_2025}. In simulating human subjects, research has progressed beyond the simple validation of correspondence between LLM outputs and human responses or interactive behavior, with some studies quantifying and adjusting for systematic biases in LLM-based simulations through empirical benchmarking~\cite{ludwig2025large, kozlowski2025simulating}. While successful validation on familiar question types does not guarantee equivalent performance in novel scenarios, such empirical grounding strengthens confidence in approaches that operate at the limits of what can be verified through observation.

\section{Open Challenges and Future Directions}

The integration of LLMs into computational social science marks a transformative moment. These models demonstrate unprecedented capability in simulating human behavior, analyzing complex social phenomena, and accelerating research workflows. Yet this promise comes with profound challenges. This discussion explores these tensions, moving from foundational research steps to visions of ``AI Social Scientists,'' and finally to ethical considerations that must guide this frontier.

\subsection{Data Synthesizing: Democratizing Data Access}

Computational social science requires large-scale, high-quality data that may not be readily accessible, creating significant barriers to scientific inquiry and reproducibility. 
Relevant behavioral datasets are often collected through digital platforms, mobile applications, and administrative systems, where access is constrained by institutional, legal, privacy, and commercial constraints.
LLM-based data synthesis offers a promising, though imperfect, approach to democratizing access. By prompting models to act as \textit{Research Subjects}, researchers can generate customized datasets ranging from survey responses~\cite{kim2023ai, dillion2023can} to group deliberation simulations~\cite{cao2025subjective, piao2025agentsociety}, particularly valuable for pre-testing hypotheses, exploring hard-to-reach populations, or modeling counterfactual scenarios without the practical and ethical burden of human experiments.

Nevertheless, critical concerns of fidelity and bias persist. 
LLMs may reproduce or amplify societal stereotypes~\cite{zhou2024unibias, kong2024gender}, raising fundamental questions about ecological validity of findings from ``in silico'' populations. 
A strong consensus is emerging: LLM-generated data should supplement, not supplant, human participant studies. Future work must develop robust validation protocols that benchmark synthetic data against real-world data and incorporate measured biases for inference~\cite{ludwig2025large,broska2025mixed}. We further advocate for transparent reporting standards in which any use of synthetic data is explicitly declared, with details of models, prompting strategies, and validation procedures.

\subsection{Data Analysis: Reconciling Predictability and Interpretability}

The tension between predictability and interpretability has long challenged computational social science~\cite{hofman2021integrating}. 
LLMs offer new possibilities to balance these objectives. With advanced reasoning, they can process vast textual data to generate plausible, human-readable hypotheses about social mechanisms~\cite{si2024can, yang2023large} while being fine-tuned as powerful predictive engines~\cite{wang2023would, mo2023large}. This synergy suits an abductive reasoning framework~\cite{brandt2021abductive}, where LLMs automate the ``abductive leap'' by observing phenomena and generating best-fit explanatory hypotheses that make surprising patterns unsurprising~\cite{duede2021social}. These can then be tested through predictive modeling, creating a virtuous cycle between interpretable theory and predictive power. Nevertheless, LLMs' capacity for robust causal inference remains limited~\cite{zevcevic2023causal, romanou2023crab}. Their hypotheses are best understood as plausible starting points that require rigorous empirical validation rather than as confirmed causal claims.

\subsection{Towards Comprehensive AI Social Scientists}

LLMs are rapidly evolving from isolated task tools into agentic systems capable of acting as integrated research partners~\cite{chen2026aiagent,swanson2025virtual}. This emerging vision of an AI Social Scientist positions these systems as co-investigators actively participating across the entire research lifecycle: hypothesis generation, experimental design, data collection, analysis, and interpretation. Recent advances in reasoning models suggest emerging abductive reasoning capabilities~\cite{kim2026reasoning,pearl2018book}, enabling LLMs to formulate novel hypotheses from deviations between social science evidence and theory~\cite{brandt2021abductive}. Such agentic architectures reflect progress in natural sciences, where ``AI Scientists'' automatically propose ideas\Revision{~\cite{o2025sparks,azher2025futuregen, zheng-etal-2025-automation}}, conduct experiments~\cite{m2024augmenting,li2025agentexpt}, and analyze results~\cite{sui2024table}.

This vision demands critical scrutiny. AI Social Scientists must complement, not replace, human insight. They excel at processing vast datasets and identifying patterns; human researchers bring theoretical grounding, ethical judgment, and creativity to ask questions that matter. If developed with care, complementarities between human and artificial intelligence could accelerate discovery while maintaining rigor. If developed without community oversight, however, LLMs could be used to flood the field with weak empirical findings disguised in fluid prose~\cite{kusumegi2025scientific}.

\subsection{Ethical Considerations}

\textbf{Privacy protection:} Governments and technology companies possess vast personal information that cannot be widely shared for fear of exposing human subjects' private information. Techniques like federated learning~\cite{mcmahan2016federated,li2020review,zhang2021survey}, which aggregate data within complex models, and differential privacy~\cite{d2015differential,oberski2020differential}, which adds noise to data, offer partial solutions by making individual data unrecoverable. Both disable data linkage and the exploratory analysis social science requires to generate novel insight. But secure data enclaves could be seeded with autonomous AI Social Scientists that enter but never leave, analyzing linked data creatively within the repository and disseminating robust findings to human researchers outside without exposing private data.

\textbf{Fair representation:} A fundamental imperative is ensuring LLM-generated or analyzed content fairly represents populations under investigation. LLMs trained on biased internet datasets can cause marginalized groups to be underrepresented or mischaracterized. Researchers must implement robust validation mechanisms~\cite{xie_using_2025}. Synthetic data or simulated populations should be rigorously compared against real-world data through statistical tests to identify and correct demographic or behavioral biases before use for inference.

\textbf{Human accountability:} Human authors must assume ultimate accountability, validating LLM outputs to prevent data fabrication or flawed analysis. While authors may not necessarily disclose every place in which the LLMs have touched the research process, such as hypothesis generation or manuscript writing, we argue for full transparency in LLM use for synthetic data generation and data analysis, including model, prompting, and validation details in order to facilitate replication and accurate scrutiny. Such transparency is the primary safeguard against the misuse of LLMs to lend false credibility to unsubstantiated claims.

\textbf{Human value alignment:} Research amplified by LLMs must align with fundamental human values and avoid societal harm~\cite{Bojic2026Towards}. The potential to simulate complex social interactions carries risks of cultural imperialism and the promotion of harmful behaviors. Existing oversight bodies, such as IRBs, may not fully assess the risks of LLM-driven research. These frameworks require adaptation, and researchers must carefully consider downstream consequences to ensure that studies promote well-being and do not exploit or endanger individuals and communities.

\textbf{Equal accessibility:} As LLMs become central to cutting-edge research, the primary barrier shifts from data access to computational resource access. This creates a ``computational divide'' risking concentration of research capabilities within elite, well-funded institutions, exacerbating researcher inequality. To foster more equitable scientific landscapes, governments and research communities should explore the use of shared computational infrastructure. Following shared data repository models that democratized information access, shared computing centers for social science could ensure LLMs' transformative potential is accessible to the broadest range of researchers.

\section{Conclusion}\label{sec::conclusion}

The field of computational social science stands at a pivotal juncture, with unprecedented access to a growing universe of behavioural digital traces and the transformative capabilities of LLMs. This review highlights multidisciplinary efforts to harness these technologies and reveals significant advancements across various domains. LLMs now demonstrate emerging potential to simulate and analyze human behaviour, enabling innovative approaches to data curation, automatic information extraction, and agent-based simulation. 
\Revision{Despite this progress, important challenges remain at both infrastructural and normative levels. Data accessibility and computational infrastructure continue to shape who can participate in LLM-based computational social science and how reliably its findings can be verified. Beyond these practical constraints, the field must also preserve human judgment, protect the integrity of the scientific process, prevent biased or fabricated findings, and resist uses of AI that exploit, misrepresent, or harm the communities under study.}
By addressing current challenges and fostering interdisciplinary collaboration, researchers can use current technologies to not only unlock new insights into social phenomena but also prepare us for a new social world suffused with AI agents~\cite{gabriel2025}.




\section*{Author Contributions Statement}
F.X. conceived the review and developed the initial outline. All authors contributed substantive content and intellectual input to the manuscript. All authors reviewed and edited the manuscript. Y.L. and J.E. supervised the work and coordinated the author team.

\section*{Conflict of Interest}
JE is a salaried visiting researcher at Google, spending 25\% of his research time there. Google had no role in the conceptualization, writing, editing or decision to publish. The other authors declare no competing interests.

\begin{table*}[htbp]
    \centering
    \includegraphics[width=\textwidth]{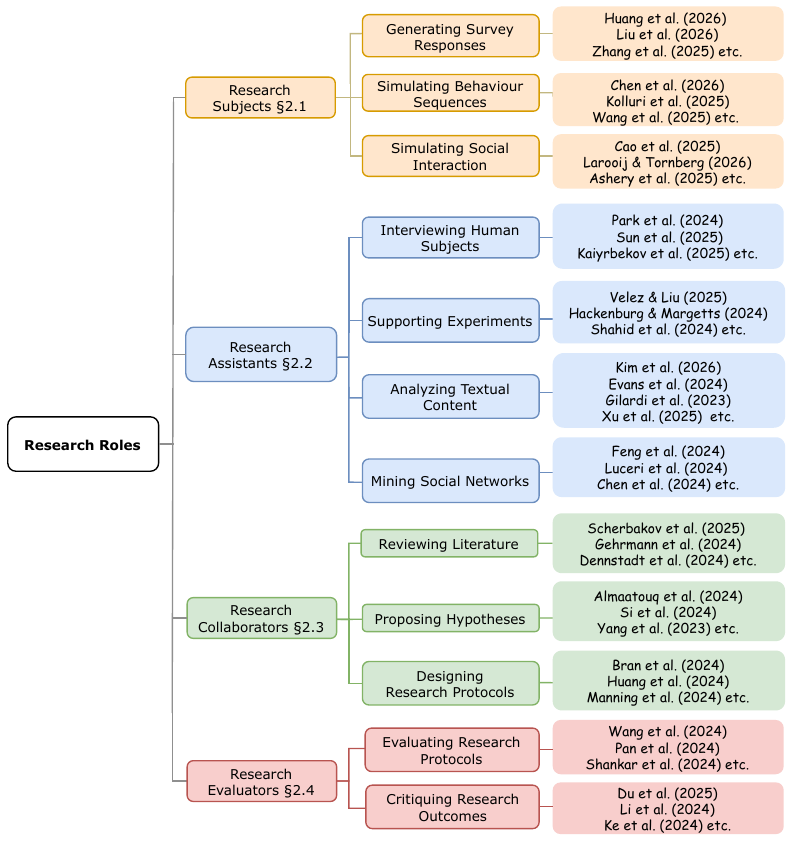}
    \caption{Representative recent work leveraging LLMs in social scientific study, organized by the research roles they play.}
\end{table*}

\begin{figure}[htbp]
    \centering
    \includegraphics[width=1\linewidth]{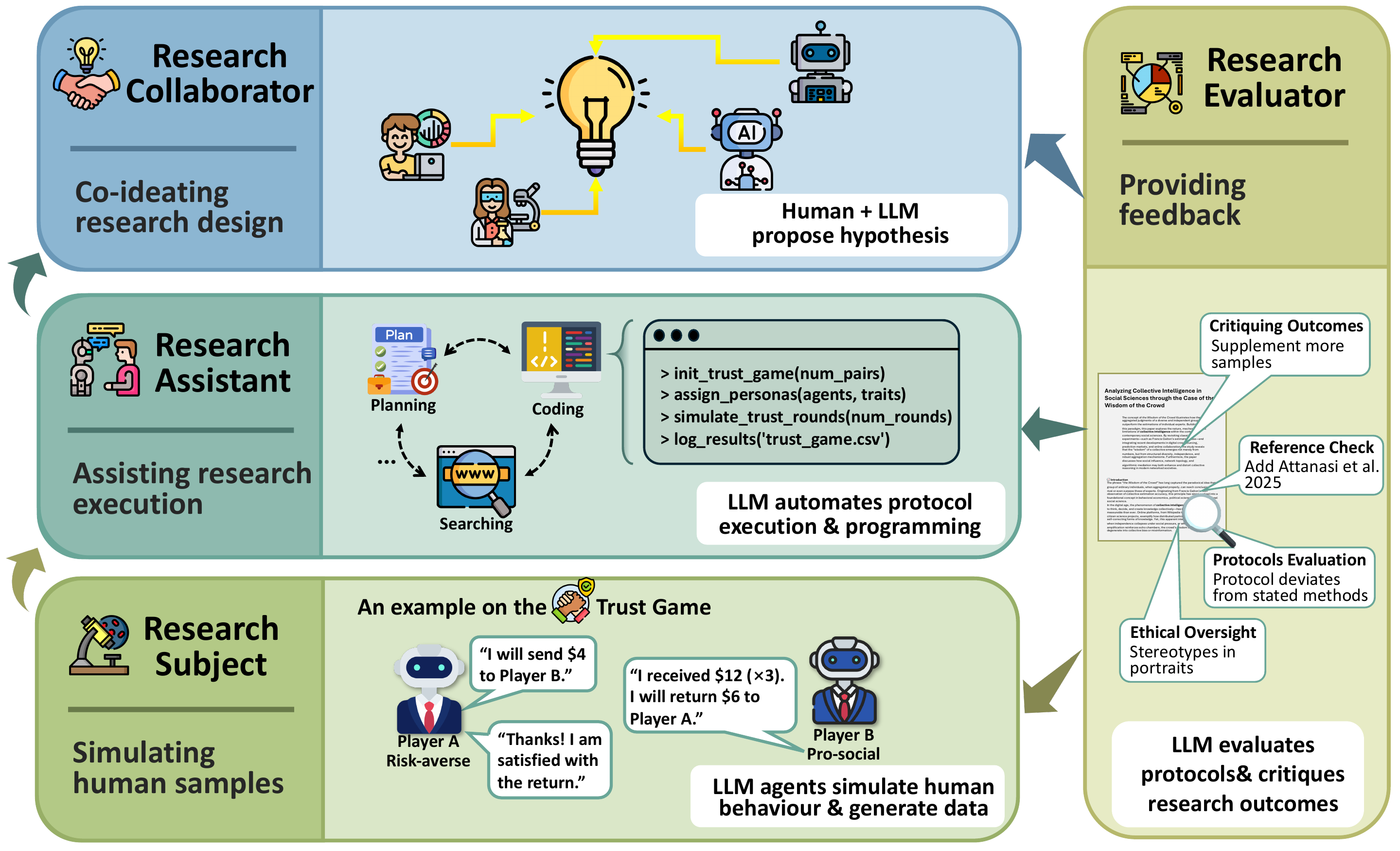}
    \caption{\textbf{Roles of LLMs in computational social science research.} 
  This conceptual framework illustrates how LLMs can engage in the end-to-end research workflow by acting as a \textit{Research Subject}, \textit{Research Assistant}, \textit{Research Collaborator} and \textit{Research Evaluator}. 
  LLMs collaborate with human researchers to propose hypotheses, automate protocol execution and programming, simulate human-like behaviour and generate synthetic data, and evaluate research protocols and outcomes through critique and ethical oversight, exemplified here by the \textit{``Trust Game~\cite{berg1995trust}''}.
  \Revision{Caption note: Arrows indicate the direction of information flow in the AI-assisted research workflow. The yellow arrows in the \textit{Research Collaborator} panel denote the human–LLM co-ideation process leading to hypothesis generation; the black dashed arrows in the \textit{Research Assistant} panel denote iterative planning, searching, and coding during protocol execution; the large green/blue arrows between panels indicate the hierarchical workflow among roles, from research ideation to execution and simulation, with evaluation feeding back into earlier stages.
  The colors are used only to visually separate the four functional roles. 
  The icons are used only as visual aids and do not convey additional information beyond their labels.
  }}
\label{fig:framework}
\end{figure}

\begin{table*}[ht]
\centering
\caption{Domain challenges and how different LLM roles (may) address them.}
\renewcommand{\arraystretch}{1.3}
\resizebox{\textwidth}{!}{
\begin{tabular}{|p{7em}|p{9em}|p{9em}|p{9em}|p{9em}|p{9em}|}
\hline
\textbf{Domain} & \textbf{Challenge} & \textbf{LLMs as Research Subjects} & \textbf{LLMs as Research Assistants} & \textbf{LLMs as Research Collaborators} & \textbf{LLMs as Research Evaluators} \\ \hline

\textbf{Sociology} &
Capturing contextual meanings while generalizing across social scales. &
\textbf{Probe} social attitudes~\cite{yin2022geomlama,kim2023ai,kozlowski2024silico}; \textbf{Model} collective behavior and social interaction mechanisms~\cite{aher2023using,xu2023exploring,gao2023s}. &
\textbf{Extract} social meanings from unstructured corpora~\cite{fung2022normsage,hua2024sadas,fan2025invisible}; \textbf{Trace} social network diffusion and anomalies~\cite{feng2024does,luceri2023leveraging,chang2024sega,chen2024large}. &
\textbf{Propose} hypothesis~\cite{yang2023large}; \textbf{Automate} social experimental design~\cite{manning2024automated}. &
\textbf{Identify} core references~\cite{hao2024hlmcite};
\textbf{Audit} methodological bias and ethical reflexivity~\cite{hayes2025conversing}. \\ \hline

\textbf{Political Science} &
Evaluating the empirical complexity of political attitudes and the interpretive richness of political discourse across diverse populations.
&
\textbf{Interrogate} ideological encoding and demographic bias~\cite{argyle2023out,kozlowski2024silico,santurkar2023whose}; \textbf{Simulate} public opinion, collective opinion dynamics~\cite{argyle2023out,piao2025emergence,tornberg2023simulating,burton_how_2024}. &

\textbf{Extract} and analyze political data~\cite{tornberg2023chatgpt,lan2024stance,wu2023large,argyle2025testing,lee_semantic_2025}; \textbf{Compose} persuasive messages~\cite{argyle2025testing,bai_llm-generated_2025,tessler2024ai}. &
(None)
&
\textbf{Provide}  meta-reviews of research outputs, surface methodological weaknesses, and critique the consistency of research designs~\cite{kozlowski2025simulating}. \\ \hline


\textbf{Psychology} &
Measuring subjective experiences while safeguarding privacy and reliability. &
\textbf{Simulate} personality~\cite{jiang2023personallm} and therapy interactions~\cite{wang2024towards,qiu2024interactive}. &
\textbf{Annotate} psychological expressions at scale~\cite{zhu2023can,kjell2024beyond}; \textbf{Support} personalized interventions~\cite{lissak2024colorful,meywirth2024designing,chen2025leveraging}. &
\textbf{Propose} psychological hypotheses~\cite{tong2024automating}; \textbf{Automate} psychometric scale design~\cite{hernandez2023ai}. &
\textbf{Evaluate} methodological quality~\cite{srinivasan2025evaluating}; \textbf{Provide} real-time feedback and training support for practitioners~\cite{stade2024large,sharma2023human}. \\ \hline

\textbf{Anthropology} &
Interpreting situated cultural meaning via regional and linguistic comparison and agent-based population studies.  &
\textbf{Simulate} cultural logics and open‑ended group interactions~\cite{tao_cultural_2024,hauser_large_2024}; \textbf{Benchmark} cultural and regional alignment in values and  knowledge~\cite{zhao_worldvaluesbench_2024,myung_blend_2024,alkhamissi2026hire,hauser_large_2024,al_project_2024,tao_cultural_2024}.
&
\textbf{Automate} ethnographic data extraction and analysis; \textbf{Facilitate} participatory research and cross‑cultural comparison;
~\cite{varnum_large_2024,zhao_enhancing_2025,dinh_multi-dialect_2024,kozlowski2025simulating}. &
\textbf{Co‑construct} hypotheses about cultural change and frameworks for transmission/variation~\cite{binz_how_2025,laurito_aiai_2025}; 
&
(None)
\\ \hline

\textbf{Economics} &
Linking boundedly rational decisions to aggregate market and policy outcomes. &
\textbf{Simulate} economic decisions~\cite{li2023large,zhang2025socioverse,lopez2025can}; \textbf{Reproduce} macro regularities~\cite{li2023large,feng2025simcity}; \textbf{Demonstrate} policy coordination~\cite{karten2025llm}. &
\textbf{Extract} macroeconomic narratives~\cite{gueta2024can}; \textbf{Generate} interpretable forecasts~\cite{yu2023temporal}; \textbf{Produce} code for study reproduction and experimental prototyping~\cite{song2025code,korinek2023generative}. &
\textbf{Propose} empirical economics hypotheses~\cite{ludwig2025large}.  &
\textbf{Evaluate} research logic~\cite{korinek2023language}; \textbf{Assess} economic paper quality~\cite{pataranutaporn2025can}. \\ \hline
\end{tabular}
}
\end{table*}

\end{document}